\documentclass[11pt]{article}

\usepackage[utf8]{inputenc}
\usepackage[T1]{fontenc}
\usepackage{amsmath,amssymb}
\usepackage{graphicx}
\usepackage{cite}
\usepackage{hyperref}
\usepackage{geometry}
\usepackage{authblk}
\usepackage{authblk}
\usepackage{datetime}

\newdateformat{monthyear}{\monthname[\THEMONTH] \THEYEAR}
\title{Spectrally Pure Frequency-Comb Photon Pairs Through Superlattice Engineering}

\author[1]{Muskan Arora}
\author[2]{Romain Dalidet}
\author[2]{Sébastien Tanzilli}
\author[2]{Laurent Labonté}
\author[1]{Jasleen Lugani\thanks{Corresponding author: jasleen@sense.iitd.ernet.in}}
\affil[1]{Indian Institute of Technology Delhi, New Delhi, India}
\affil[2]{Université Côte d'Azur, CNRS, Institut de Physique de Nice (INPHYNI), Nice, France}
\date{\monthyear\today}
\begin{document}
\maketitle
\begin{abstract}
In this work, we numerically exploit superlattice engineering in lithium niobate-on-insulator waveguides for generating spectrally pure photon-pair states in a frequency-comb structure spanning telecommunication band. Considering type-II phase matched spontaneous parametric down conversion process in a superlattice waveguide, we examine the influence of waveguide design parameters on the output biphoton spectra, thus providing a strategy for frequency-domain quantum state engineering. Based on this analysis, we propose an optimized superlattice waveguide design that supports multiple high-purity, spectrally factorable photon pair states arranged in a frequency comb pattern, spanning 124 nm with a channel spacing of 7–8 nm. The proposed source holds a strong potential for frequency-domain quantum technologies, including wavelength-multiplexed quantum communication and quantum spectroscopy.
\end{abstract}

The generation of spectrally pure photon pairs is a key requirement for scalable photonic quantum technologies, including linear optical quantum computing, boson sampling, and quantum networks, where interference between photons from independent sources requires high spectral indistinguishability \cite{Wang2025,Grice1997,Uren2006,Mosley2008PRL,Spring2017}. In spontaneous parametric down-conversion (SPDC), spectral correlations naturally arise from energy conservation and phase-matching constraints, reducing the purity of heralded single photons. While spectral filtering can mitigate these correlations, it inevitably introduces losses and degrades heralding efficiencies \cite{Branczyk2010,MeyerScott2017}. Considerable efforts have therefore been devoted to engineering factorable joint spectral amplitudes through dispersion engineering, group-velocity matching, pump shaping, custom quasi-phase matching, and tailored nonlinear profiles \cite{GarayPalmett2007,Cohen2009,Branczyk2011,Pickston2021,PovedaHospital2023,Xin2022,Yadav2025}.
Beyond spectral purity, emerging frequency-domain quantum technologies require precise control over the spectral structure of photon-pair states. Recent works have demonstrated programmable spectral-state engineering using nonlinear interferometry, nonlinear quantum interference, multidimensional spectral shaping, and domain-engineered nonlinear crystals \cite{Cui2021,Wei2023,Shukhin2024,Hurvitz2024}. These developments mark a transition from the generation of pure photon pairs towards the engineering of arbitrary joint spectral amplitudes tailored to specific quantum applications.
\\
A particularly powerful approach relies on nonlinear crystal superlattices, where nonlinear interaction regions are separated by linear propagation sections, giving rise to interference-controlled phase-matching functions \cite{Paterova2020}. Such structures have enabled the generation of comb-like biphoton spectra and frequency-domain state engineering \cite{Toa2021,Toa2023}. However, while previous studies have focused either on spectrally pure photon pairs or on spectrally structured quantum states, the simultaneous achievement of both remains largely unexplored. 
\\
Here, we investigate how superlattice engineering can be used to generate spectrally pure photon-pair frequency combs in lithium niobate-on-insulator (LNOI) waveguides. Through a systematic numerical study of the superlattice design parameters, we establish design guidelines linking the pump bandwidth, stack length, gap length, and number of gaps to the spectral properties of the generated biphoton states. Based on this analysis, we identify an optimized structure supporting multiple spectrally factorable photon-pair states across a broad telecom bandwidth, with a spectral purity of approximately 99\% for individual comb lines. Importantly, our study is conducted using realistic experimental parameters and is intended to provide practical guidelines for device implementation. We further assess the robustness of the proposed design against fabrication tolerances, showing that high spectral purity can be maintained despite variations in the poling period. These results provide a practical route towards the realization of integrated frequency-comb photon-pair sources for wavelength-multiplexed quantum photonic applications.\\
We focus on a type-II phase matched SPDC process in an LNOI waveguide featuring a non-uniform, superlattice-type ferroelectric domain profile. Fig. 1 shows the schematic of the the waveguide cross-section which is characterized by top width $w_{\text{t}}$, etching depth $h_{\text{e}}$, LN film thickness $h_{\text{f}}$, and  sidewall angle $\theta$.

\begin{figure}[h]
\centering
        \includegraphics[width= 6 cm]{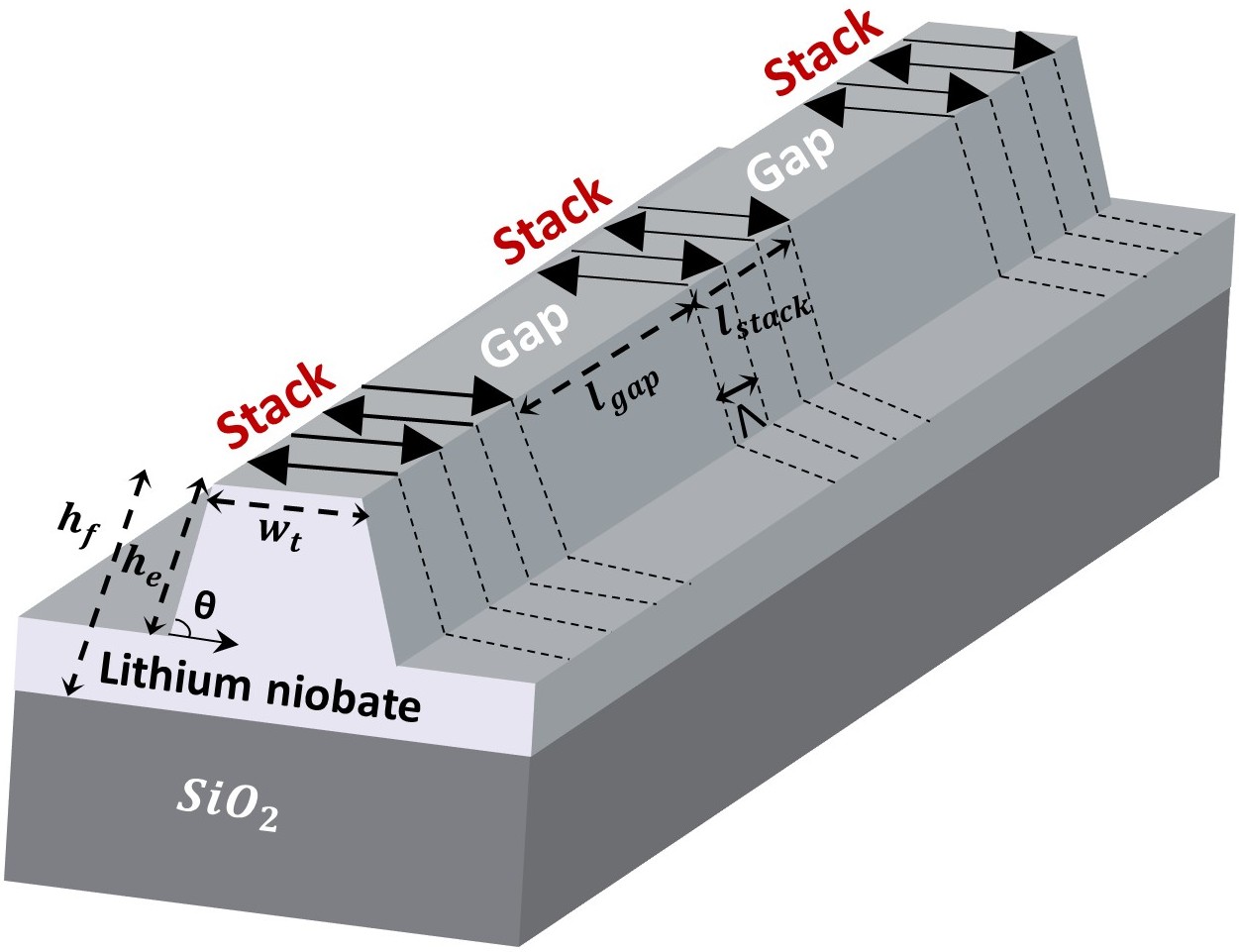}
        \caption{Schematic of LNOI superlattice waveguide structure}
\end{figure} 
The longitudinal structure comprises a periodic sequence of poled stack regions, containing periodically poled domains, separated by unpoled gap regions of the same material. 
The spatial arrangement of the superlattice is determined by the lengths of the stack and gap regions. The length of each stack region, $l_{\text{stack}}$, depends on the number of nonlinear domain inversions within a stack, $n_{\text{nl}}$, and the poling period, $\Lambda$, and is given by $l_{\text{stack}} = n_{\text{nl}}.\frac{\Lambda}{2}$.
The length of the gap region, $l_{\text{gap}}$, is defined as $m_{\text{gap}}$ times the stack length, i.e. 
$l_{\text{gap}} = m_{\text{gap}}l_{\text{stack}}$, where $m_{\text{gap}}$ determines the gap length relative to the stack length. 
For a superlattice comprising multiple stack and gap regions, the number of stack regions, $n_{\text{stack}}$, is one greater than the number of gap regions, $n_{\text{gap}}$, i.e., $n_{\text{stack}} = n_{\text{gap}} + 1$. 
The total length of the superlattice structure, $L_{\text{total}}$, is given by the sum of the total lengths of all stack and gap regions, i.e., $L_{\text{total}} = L_{\text{stack,total}} + L_{\text{gap,total}}$, where $L_{\text{stack,total}} = n_{\text{stack}}l_{\text{stack}}$ and $L_{\text{gap,total}} = n_{\text{gap}}l_{\text{gap}}$ represent the total lengths of the stack and gap regions, respectively.
As the pump field propagates through the superlattice waveguide, photon pairs generated via SPDC across different nonlinear regions accumulate position-dependent propagation phases while traversing through the successive stack and gap regions. Consequently, the probability amplitudes associated with the pair generation in the individual domains interfere coherently, resulting in a pronounced spatial modulation of the biphoton spectrum.
To understand the spectral properties of generated photons, we focus on the experimentally measurable quantity, joint spectral intensity (JSI), \(\left|f(\omega_s,\omega_i)\right|^2\), which is defined as the squared magnitude of the joint spectral amplitude (JSA), \(f(\omega_s,\omega_i)\), of the generated two-photon state. The JSA is determined by the product of the pump envelope function (PEF), \(\alpha(\omega_s,\omega_i)\), and the phase-matching function (PMF), \(\phi(\omega_s,\omega_i)\), given by \cite{mosley2008conditional}
\begin{equation}
f(\omega_s,\omega_i)=\alpha(\omega_s,\omega_i),\phi(\omega_s,\omega_i).
\end{equation}
where 
$\alpha(\omega_s, \omega_i) \propto \exp\!\left[-\frac{(\omega_s+\omega_i-\omega_p)^2}{\sigma_p^2}\right]$, represents the spectral envelope of the pump laser; $\omega_{p,s,i}$ is the pump,signal and idler frequency, and $\sigma_p$ denotes the spectral bandwidth of the pump.\\
For a superlattice structure, the PMF accounts for the combined phase-matching contributions from \(N\) ferroelectric domain inversions from different regions and can be written as
\cite{kitaeva2005characterization}
\begin{equation}
\phi(\omega_s,\omega_i) = \sum_{n=1}^{N} \chi_n l_n \operatorname{sinc}\left(\frac{\Delta_n}{2}\right)
\exp\left(-\frac{i\Delta_n}{2} + i\sum_{m=1}^{n}\Delta_m\right),
\label{eq:intensity_phase_matching}
\end{equation}
where, $\chi_n$, $l_n$, and $\Delta_n$ represent the nonlinear susceptibility, length, and phase mismatch corresponding to $n$th domain segment, respectively \cite{toa2022broadband,kitaeva2005characterization}. 
We define $I(\omega_s,\omega_i)$ as the combined phase-matching function (PMF) intensity resulting from the individual stack and gap regions of the superlattice structure.  Normalized to the total device length \(L_{\mathrm{total}}\), this intensity $I(\omega_s,\omega_i)$ is given by
\cite{kitaeva2005characterization,toa2022broadband,Toa2021}
\begin{equation}   I(\omega_s,\omega_i) \propto \frac{1}{L_{\text{total}}^2}\left|\phi(\omega_s,\omega_i)\right|^2
\end{equation}
Structural engineering of the superlattice waveguide provides an effective approach for tailoring the spectral features of the down-converted photon pairs generated via SPDC \cite{toa2022broadband}. We numerically investigate this in an optimized LNOI waveguide geometry which can generate spectrally uncorrelated photon pairs \cite{arora2026group}. Along with the LNOI waveguide cross-section, the superlattice parameters, such as the number of gaps and stacks, as well as their lengths, provide additional degrees of freedom for tailoring the output two-photon spectrum.
Here, we focus on generating a spectrally uncorrelated, frequency-comb-like state, the spectral properties of which could be controlled by varying the superlattice parameters appropriately.
We select an LNOI waveguide geometry with the top width $w_t = 1500$ nm, etching depth $h_e = 400$ nm, film thickness $h_f = 800$ nm, and sidewall angle of $80^{\circ}$. When periodically poled with a poling period ($\Lambda$) of 3.64 $\mu$m, this geometry, supports type II SPDC process resulting in the generation of orthogonally polarized, spectrally pure photon pairs at 1550 nm as reported in our earlier works\cite{arora2026group}. With the waveguide cross-section and poling period fixed, we systematically examine the influence of the superlattice parameters, namely the number of gaps ($n_{gap}$), stack length ($l_{stack}$), and gap length ($l_{gap}$), on the phase-matching function intensity (I) (Eq. 7) and the JSI of the two-photon output state.\\\\
\textbf{Effect of changing number of gaps:}
To understand how changing the number of gaps in the superlattice structure shapes the generated biphoton spectrum, we first take a uniformly poled waveguide without gap regions as the reference structure and progressively introduce gaps between the nonlinear stacks. For the given study, the stack and gap lengths are both fixed at 2 mm, and the pump bandwidth is set to 3 nm. Figure 2 shows the evolution of the JSI in the frequency domain as the number of gaps increases, with the corresponding phase-matching function intensity (I) in the wavelength domain shown as insets. 
\begin{figure}
\centering
        \includegraphics[width= 13 cm]{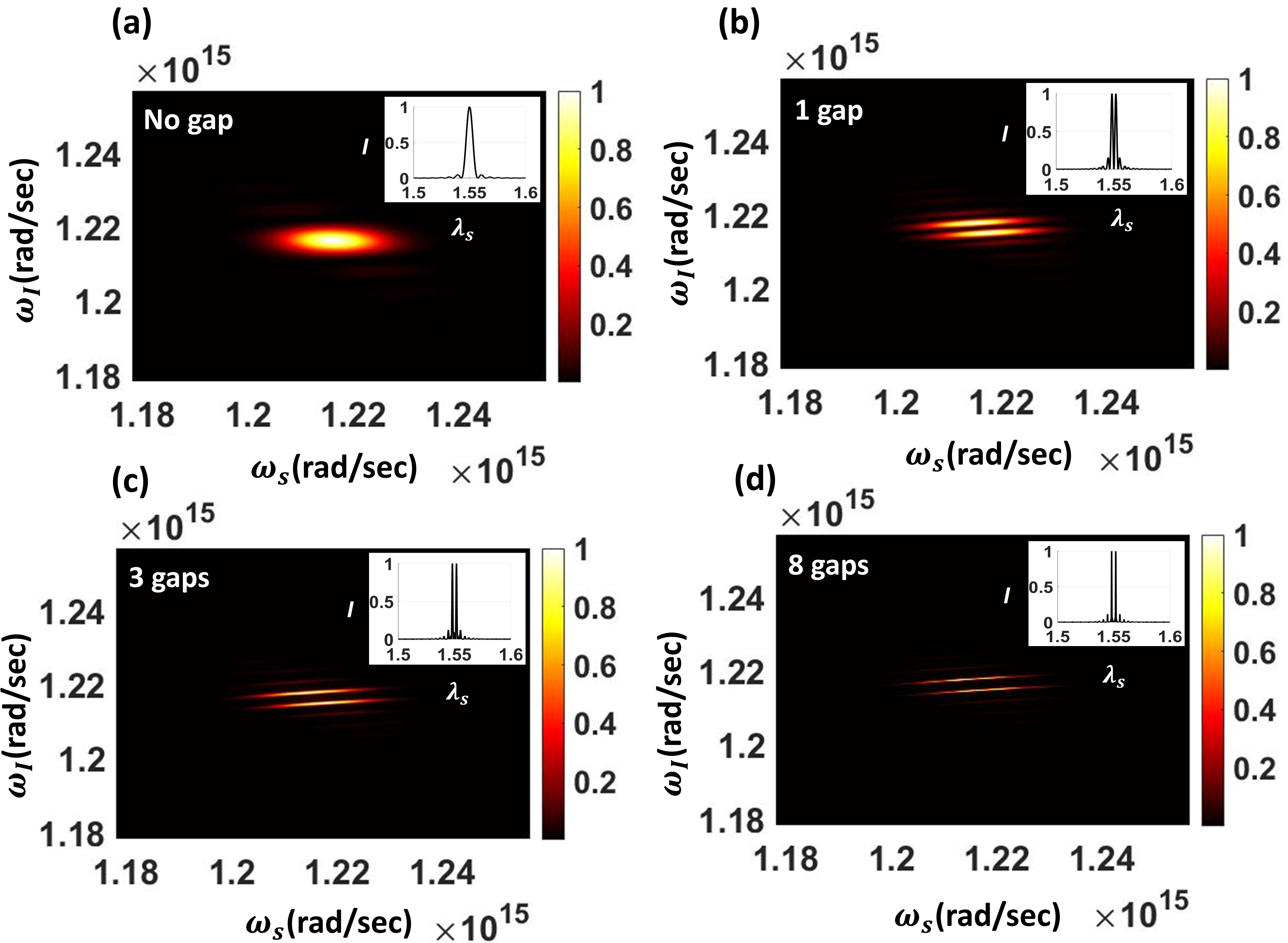}
    \caption{Effect of changing number of gaps on two-photon output state for different cases (a) No gaps (b) 1 gap (c) 3 gaps (d) 8 gaps }
\end{figure} 
The results indicate that increasing the number of gaps does not alter the number of spectral peaks, but progressively modifies their spacing and width. For the uniformly poled 2-mm-long waveguide, a single high-intensity peak centered near 1550 nm is observed, as expected for a conventional periodically poled structure (Fig. 2(a)). Introducing a 2-mm gap between two 2-mm-long nonlinear stacks splits this peak into two distinct peaks around 1550 nm (Fig. 2(b)), resulting from interference between biphoton amplitudes generated in the spatially separated nonlinear regions. Further increasing the number of gaps to 3 (Fig. 2(c)) and 8 (Fig. 2(d)) preserves the two-peak structure, while gradually narrowing the peaks and slightly increasing their spectral separation.
\\\\
\textbf{Effect of changing the stack length}: 
We study the effect of varying the stack length $l_{stack}$ in a superlattice on the generated biphoton state, keeping the gap length fixed at 1.66 mm. Starting with a reference structure of total length 5 mm , with one gap and two stacks of equal length (1.66 mm each), we progressively decrease the length of the stack regions in multiples of \(1/3n\) of 5 mm, where \(n=2,3,4\).
Figure 3 presents the resulting variation in the JSI, along with the corresponding phase matching function intensity (I) shown as insets.
\begin{figure}[h]
\centering
        \includegraphics[width= 12 cm]{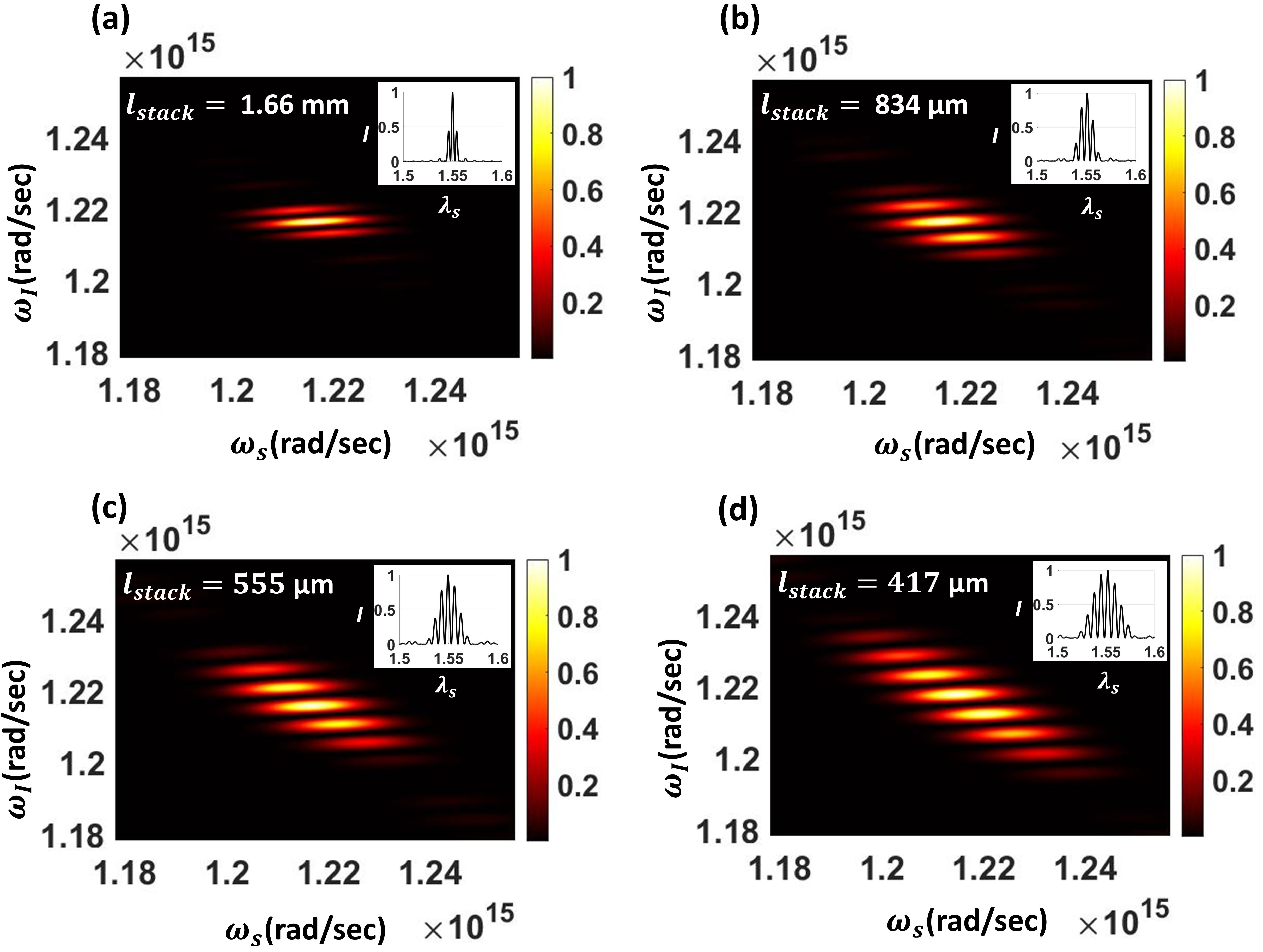}
        \caption{Effect of changing the length of stack region to (a) 1.66 mm (b) 834 $\mu m$ (c) 555 $\mu m$ (d) 417 $\mu m$ on two-photon output spectra} 
\end{figure}
The pump bandwidth for these simulations is taken to be 1.5 nm. From the Fig., we observe that as $l_{stack}$ decreases, the spectral peaks spread over a wider bandwidth, producing a comb-like spectrum with multiple high-intensity peaks. Shorter stacks therefore yield a broader frequency-comb-like biphoton state. 
Also, most of these spectral peaks appear in the vicinity of the useful telecom wavelength band, making the design attractive for integrated quantum photonic applications. \\\\
\textbf{Effect of changing the length of the gap region:}
To determine how changing the gap length ($l_{gap}$) influences the generated biphoton spectrum, we consider the superlattice structure with fixed $l_{stack}$ = 417 $\mu m$ and a single gap of length 1.66 mm, corresponding to the configuration shown in Fig. 3(d). We then increase the gap length to two and three times this value to determine how the biphoton spectrum changes. 
Figure 4(a-b) shows the evolution of the JSI and respective phase-matching function intensity (I) (see insets) as the gap length is increased to 3.33 mm (2 times 1.66 mm) and 5 mm ($\approx$ 3 times 1.66 mm), respectively.  
The results show that increasing the gap length decreases the spectral separation between adjacent comb peaks, leading to a denser comb structure. Thus, the gap length provides a direct means of controlling the comb spacing. By adjusting the gap length, the spectral modulation period can therefore be tuned, enabling the realization of frequency combs with different channel spacings suited to specific applications.
\begin{figure}[h]
\centering
        \includegraphics[width= 13 cm]{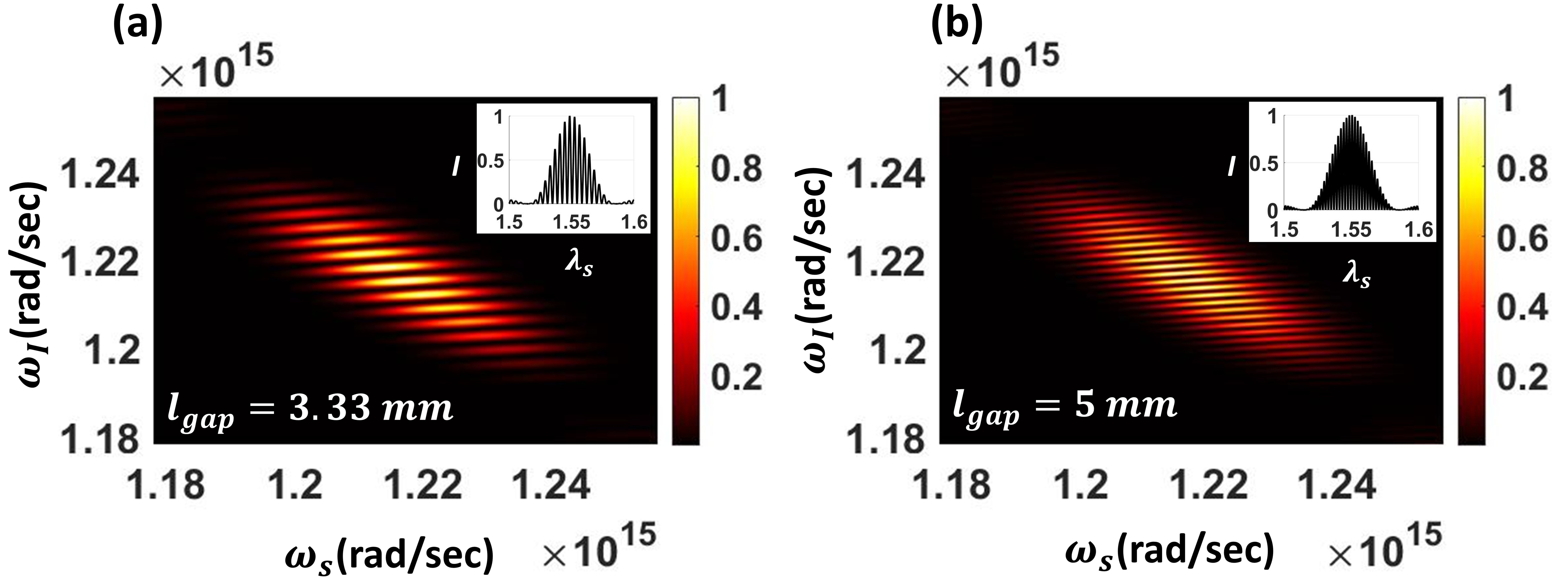}
        \caption{Effect of changing the length of gap region on two-photon output spectra}
\end{figure} 
\\\\
\textbf{Optimized superlattice waveguide design:}
 The parametric studies that we conducted establish clear control over the spectral properties of the biphoton frequency comb through the superlattice parameters. The stack length primarily determines the overall spectral bandwidth and number of comb lines, while the gap length controls their spectral spacing. The number of gaps further influences the bandwidth and separation of individual spectral states. Appropriate tailoring of these parameters can thus enable broadband biphoton frequency combs with well-resolved spectral peaks, offering potential for various frequency-domain-encoded quantum applications. Figure 5 illustrates the JSI for one such optimized superlattice configuration for an LNOI waveguide, characterized by an $l_{stack}$ of (182 $\mu m$), $n_{gap}$ (1), $l_{gap}$ (1.82 mm) and length of total design ($L_{total}$) (2.18 mm). The horizontally elongated shape of the JSI peaks indicates the generation of spectrally uncorrelated photon-pair states, as will be further confirmed by the Schmidt decomposition analysis. The given spectra spans around 124 nm in the telecom wavelength region while maintaining an approximately (7-8) nm separation between adjacent peaks. This provides well-resolved spectral channels that are beneficial for parallel quantum information processing. Fig. 5b shows the JSI of the individual comb teeth. 
\begin{figure}[htp]
\centering
  \includegraphics[width= 13 cm,height = 5 cm]
{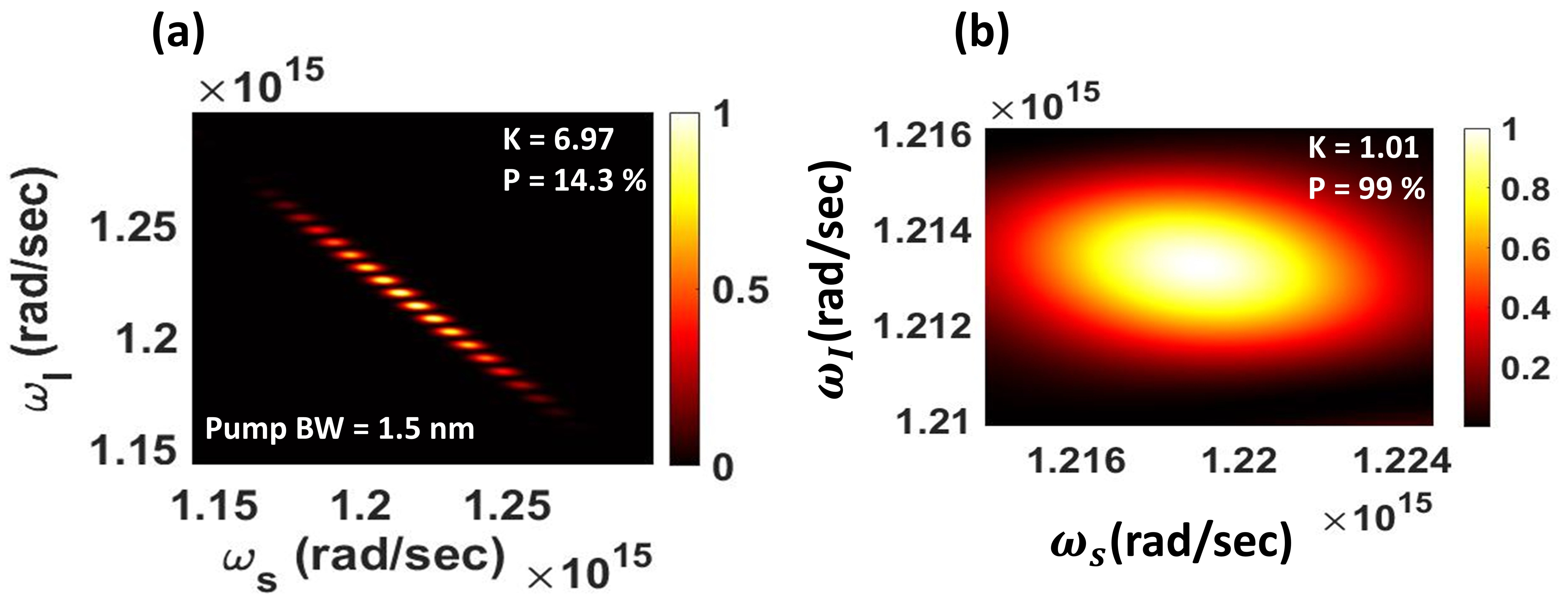}
  
        \caption{JSI of the optimized superlattice waveguide design: (a) complete frequency comb spectrum and (b) an individual spectrally factorable comb peak} 
\end{figure} 
To quantize the spectral correlations of the generated state, we perform  Schmidt decomposition on complex JSA of the resulting two-photon spectrum and evaluate the corresponding Schmidt number, K which comes out to be around 6.99, considering the entire JSI structure (Fig. 5a), while for the individual spectral state, K comes out to be close to unity indicating a spectral purity of approximately 99$\%$ (Fig. 5b). Furthermore, we observe that the overall Schmidt number increases with the number of spectral peaks and is influenced by the shape and distribution of the individual JSI peaks. Thus, the proposed design enables multiple high-purity, spectrally uncorrelated photon-pair channels, providing a multifunctional architecture for high-visibility quantum interference and wavelength-multiplexed quantum photonic systems offering a promising pathway toward scalable quantum technologies.\\
 To assess the robustness of the proposed superlattice design under realistic fabrication conditions, we evaluate its sensitivity to variations in the poling period $\Lambda$, which is the most critical parameter influencing the spectral characteristics of the generated two-photon state. In our LNOI waveguide fabrication process, the poling period can be controlled within a fabrication tolerance of $\pm$10 nm. Figure 6 presents the generated phase matching function intensity spectra (I) for different poling periods ($\Lambda$) values: (a) 10 nm below the optimized value, (b) the optimized value, and (c) 10 nm above the optimized value. It can be seen that decreasing the $\Lambda$ by 10 nm from the optimized value shifts the generated two-photon spectrum toward longer wavelengths, while increasing $\Lambda$ by 10 nm shifts the spectrum towards the shorter wavelengths. However, despite the spectral shifts induced by variations in  $\Lambda$, the corresponding JSI and Schmidt decomposition analysis (Fig. 6(d-f)) indicates that the spectral correlation properties of the generated photon pairs do not change much, with the photons preserving their spectrally uncorrelated nature. It is important to note that, although the present study considers fabrication variations only in the poling period, our earlier studies have demonstrated that changes in the other waveguide cross-sectional parameters can likewise shift the phase-matched wavelengths. Nevertheless, such shifts have negligible influence on the spectral properties of the generated photons\cite{arora2024avoiding}.
\begin{figure}[htp]
\centering
        \includegraphics[width= 13 cm]{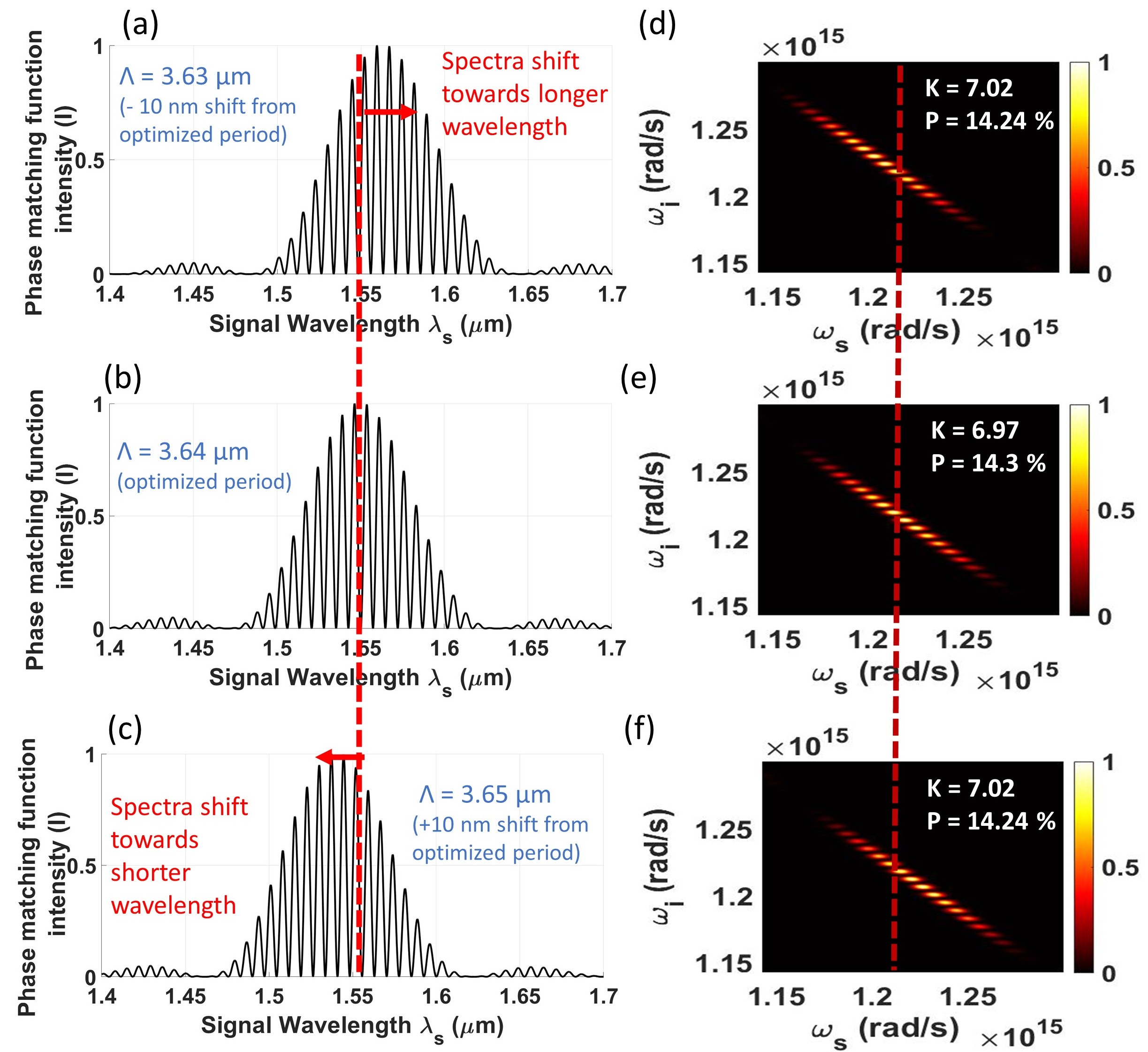}
        \caption{Two-photon spectra for poling periods detuned from the optimized value by (a) $-10$ nm, (b) $0$ nm, and (c) $+10$ nm, with the corresponding JSIs shown in (d–f), respectively} 
\end{figure} 

In conclusion, we employ superlattice engineering in LNOI waveguides to realize multiple spectrally uncorrelated, high-purity photon-pair states in the telecom band through a type-II SPDC process. A systematic analysis of the superlattice parameters leads to an optimized, multifunctional design that generates a comb-like two-photon spectrum consisting of multiple high-purity, spectrally factorable photon-pair states spanning
$\approx$ 124 nm, with peak separation of 7–8 nm. The optimized structure further demonstrates robustness to variations in the critical fabrication parameter, supporting its practical implementation. The proposed superlattice engineering in LNOI waveguides provides a versatile approach for building scalable, spectrally engineered quantum light sources for different quantum photonic applications.\\\\
\textbf{Funding.} This work is supported by ANRF (ANRF/ARG/2025/006130/PS); DIA-CoE, IIT Delhi (DFTM/03/3203/P/39/JATC-P2QP-15/462/D(R$\&$D)/2023) and PhD scholarships from the Ministry of Education (MoE), India. JL acknowledges the SSHN fellowship (2024) from the Embassy of France. The authors further acknowledge
financial support from the Agence Nationale de la
Recherche (ANR) through the projects EQUINE (ANR-
23-QUAC-0001). \\ \\
\textbf{Disclosures.} The authors have no conflicts to disclose. \\ \\
\textbf{Data availability.} The data supporting the findings of this work can be available from the authors upon reasonable request.
\bibliographystyle{unsrt}
\bibliography{sample}

\end{document}